\documentclass[acmsmall,screen]{acmart}
\usepackage{enumitem}
\usepackage{graphicx}
\usepackage[most]{tcolorbox}

\tcbset{
  boxsep=0pt,
  left=2pt,
  right=2pt,
  top=2pt,
  bottom=2pt,
  toptitle=1pt,
  bottomtitle=1pt,
  before skip=4pt,
  after skip=2pt
}

\newtcolorbox{paperbox}[1]{
  enhanced,
  width=\columnwidth,
  colback=black!7,
  frame hidden,
  borderline west={2pt}{0pt}{black!80},
  sharp corners,
  boxsep=0pt,
  left=6pt,
  right=5pt,
  top=5pt,
  bottom=5pt,
  before skip=6pt,
  after skip=6pt,
  fontupper=\small,
  before upper={
    \textbf{\color{black}Answer to #1.}\par
    \vspace{2pt}
  }
}

\usepackage{booktabs}
\usepackage{multirow}
\usepackage{longtable}
\usepackage{colortbl}
\usepackage{tabularx}
\usepackage{array}
\setcopyright{none}
\renewcommand{\footnotetextcopyrightpermission}[1]{}

\usepackage{xspace}
\newcommand{\toolname}{\textsc{AutoTestSense}\xspace}
\newcolumntype{C}{>{\centering\arraybackslash}X}

\title{Scaling Commonsense Test Oracles:  Automatically Mining Testing Commonsense from Mobile App Bug Reports}

\ccsdesc[500]{Software and its engineering~Software testing and debugging}
\keywords{Commonsense, Testing Oracle, Bug Report, Data Mining}

\begin{document}

\author{Zheng Ding}
\email{dingzheng@bit.edu.cn}
\affiliation{
  \department{School of Computer Science and Technology}
  \institution{Beijing Institute of Technology}
  \city{Beijing}
  \country{China}
}

\author{Bo Liu}
\email{liubo26@nankai.edu.cn}
\affiliation{
  \institution{Nankai University}
  \city{Tianjin}
  \country{China}
}

\author{Yanjie Jiang}
\email{2990094974@qq.com}
\affiliation{
  \department{School of Computer Software}
  \institution{Tianjin University}
  \city{Tianjin}
  \country{China}
}

\author{Yuxia Zhang}
\email{yuxiazh@bit.edu.cn}
\affiliation{
  \department{School of Computer Science and Technology}
  \institution{Beijing Institute of Technology}
  \city{Beijing}
  \country{China}
}

\author{Hui Liu}
\authornote{Corresponding author.}
\email{liuhui08@bit.edu.cn}
\affiliation{
  \department{School of Computer Science and Technology}
  \institution{Beijing Institute of Technology}
  \city{Beijing}
  \country{China}
}

\begin{abstract}
Detecting functional bugs in mobile applications remains challenging
because reliable test oracles are often unavailable. Prior studies have
shown that testing commonsense, i.e., behavioral expectations that users
naturally take for granted, can provide useful oracle knowledge.
However, such knowledge is still largely constructed through manual
analysis, limiting its scale and behavioral coverage.
In this work, we present \toolname, an automated approach for mining
reusable testing commonsense from mobile app bug reports. \toolname
first extracts structured instance-level commonsense rules that capture
the behavioral expectation violated by a reported failure together with
its applicable context. It then groups semantically related rules and
uses LLM-based generalization and consolidation to derive reusable
generalized rules while preserving meaningful context-specific
conditions. During testing, relevant rules are retrieved according to
the observed execution context and supplied as external behavioral
knowledge to existing LLM-based GUI bug-detection techniques.
Applying \toolname to 4,634 real-world bug reports from 868 Android
applications yields 1,399 generalized commonsense rules. Human evaluation
shows that these rules faithfully capture the behavioral expectations
underlying their source bugs and are generally judged to represent valid,
reusable testing commonsense.  Comparison with prior manual analysis further supports the quality of the automatically extracted rules and shows that \toolname can
complement manual analysis by identifying additional reusable
commonsense.  We additionally augment three LLM-based GUI bug-detection
techniques under two MLLM backbones with the mined knowledge. Across
all evaluated configurations, commonsense augmentation increases true
positives while reducing false positives, with F1 improvements of
8--28 percentage points.
These results demonstrate that high-quality testing commonsense can be
automatically acquired and generalized from real-world bug reports at
scale, providing reusable behavioral knowledge that strengthens existing
mobile app test oracles.
\end{abstract}

\fancypagestyle{reviewfirst}[firstpagestyle]{\fancyfoot{}}
\maketitle
\thispagestyle{reviewfirst}
\fancyfoot{}
\section{Introduction}
\label{section:introduction}

Automated mobile testing approaches can increasingly exercise diverse
application behaviors, yet determining whether the observed behaviors are
correct remains difficult~\cite{Choudhary15Automated}. This limitation is
particularly important for functional bugs, which often manifest as
semantically incorrect application behavior without triggering crashes or
exceptions~\cite{xiong2023empirical}. Detecting such failures therefore
depends on reliable test oracles that capture what an application is
expected to do under a given execution context, a long-standing challenge known as the test oracle problem~\cite{Barr15Oracle}.

Prior studies have shown that commonsense behavioral expectations can
provide useful oracle knowledge for mobile app testing
~\cite{zaeem2014automated,fan2025commonsense}. For example, user-entered
content should not disappear unexpectedly, and an actionable UI element
should normally produce an observable response. Such expectations are
often shared by users across applications with similar functionality or
interaction semantics, even when they are not explicitly documented as
requirements. In this work, we refer to these reusable behavioral
expectations, together with the contexts in which they apply, as
\emph{testing commonsense}. 
Despite its promise, commonsense-based testing faces a fundamental
scalability bottleneck: the commonsense itself is still largely identified,
abstracted, and formulated manually~\cite{fan2025commonsense}. Such manual
construction limits both the amount of knowledge that can be collected and
the range of behaviors it can cover. The key question is therefore whether
testing commonsense can be acquired automatically at scale.

Mobile app bug reports offer a rich source for the automated acquisition of testing commonsense. Bug reports document concrete failures precisely because the observed behavior violates some expectation of users or developers. The reported failure can therefore provide evidence from which the underlying behavioral expectation may be recovered. However, converting individual reports into reusable testing commonsense faces a fundamental challenge: {distinguishing application-specific software requirements from genuine, generalizable commonsense expectations}. This semantic challenge is further compounded by extraction and generalization hurdles. At the report level, behavioral expectations are often buried in noisy descriptions and entwined with narrow implementation details. At the repository level, semantically related expectations are scattered across different reports in diverse forms and levels of abstraction. Automated commonsense acquisition must therefore disentangle generalizable expectations from report-specific noise, while preserving the contextual conditions that dictate when a commonsense rule applies.

To address these challenges, we present \toolname, an automated approach
for mining and generalizing testing commonsense from mobile app bug
reports. \toolname first analyzes each reported failure and extracts a
structured \emph{instance-level commonsense rule} that captures the
relevant situation, behavioral expectation, and applicability conditions
while removing unnecessary application-specific details. It then performs
cross-report abstraction. Semantically related rules are organized through
Shared Nearest Neighbor (SNN)-based grouping and further examined through
LLM-based generalization and consolidation to derive reusable
\emph{generalized commonsense rules} while retaining meaningful
context-specific distinctions. During testing, \toolname matches the
observed execution context against the resulting knowledge base and
provides relevant rules as external behavioral knowledge to existing
LLM-based GUI bug-detection techniques. Thus, \toolname separates the
acquisition of reusable oracle knowledge from the downstream techniques
that consume it.

We conduct a comprehensive empirical evaluation to examine whether testing commonsense can be automatically acquired at scale and whether the resulting knowledge is useful for mobile app testing. 
First, \toolname successfully extracts 1,399 generalized commonsense rules from 4,634 real-world bug reports. 
Human evaluation yields mean scores of 4.44--4.97 across the five quality dimensions. 
In the 183 reports for which both approaches identify commonsense, the two annotators preferred our automatically extracted rules over the manually identified principles in 62.84\% and 63.39\% of the paired comparisons, respectively.
Second, we integrate the mined knowledge into three LLM-based GUI bug-detection techniques under two different MLLM backbones. Commonsense augmentation consistently increases true positives while reducing false positives across all six configurations, yielding F1 improvements of 8--28 percentage points. 
Third, our cost analysis shows that the knowledge base can be constructed from thousands of real-world reports with manageable computational and monetary overhead. 
Finally, an ablation study shows that commonsense generalization further improves F1-score by 3.44--6.56 percentage points over directly using instance-level rules.
Collectively, these results show that testing commonsense can be automatically acquired,
generalized, and effectively reused at scale.

In summary, this paper makes the following contributions:

\begin{itemize}[leftmargin=0.65cm]

    \item \textbf{Automated acquisition and generalization of testing
    commonsense.}
    We propose \toolname, which automatically extracts structured
    behavioral expectations from mobile app bug reports and consolidates
    semantically related expectations into reusable generalized
    commonsense rules while preserving their applicability contexts.

    \item \textbf{A large-scale testing commonsense knowledge base.}
    Applying \toolname to 4,634 real-world bug reports from 868
    applications yields a knowledge base containing 1,399 generalized
    commonsense rules, substantially expanding the amount of reusable
    behavioral knowledge available for mobile app testing.

    \item \textbf{An empirical evaluation of knowledge quality and
    downstream utility.}
    We show through human evaluation and comparison with prior manual
    analysis that the automatically constructed rules provide
    high-quality testing commonsense. Integrating the mined knowledge into
    existing LLM-based GUI bug-detection techniques consistently improves
    functional bug detection across different testing approaches and MLLM
    backbones, while ablation results demonstrate the additional value of
    cross-report generalization.
\end{itemize}

\section{Approach}
\label{section:approach}
\begin{figure*}[t]
    \centering
     \begin{tcolorbox}[
        enhanced,
        sharp corners,
        colback=white,
        colframe=black,
        boxrule=1pt,
        drop shadow={black!50!white},
        left=0pt, right=-1pt, top=0pt, bottom=0pt,
        boxsep=2pt,
        width=1.0\linewidth
    ]
    \includegraphics[width=1.0\linewidth]{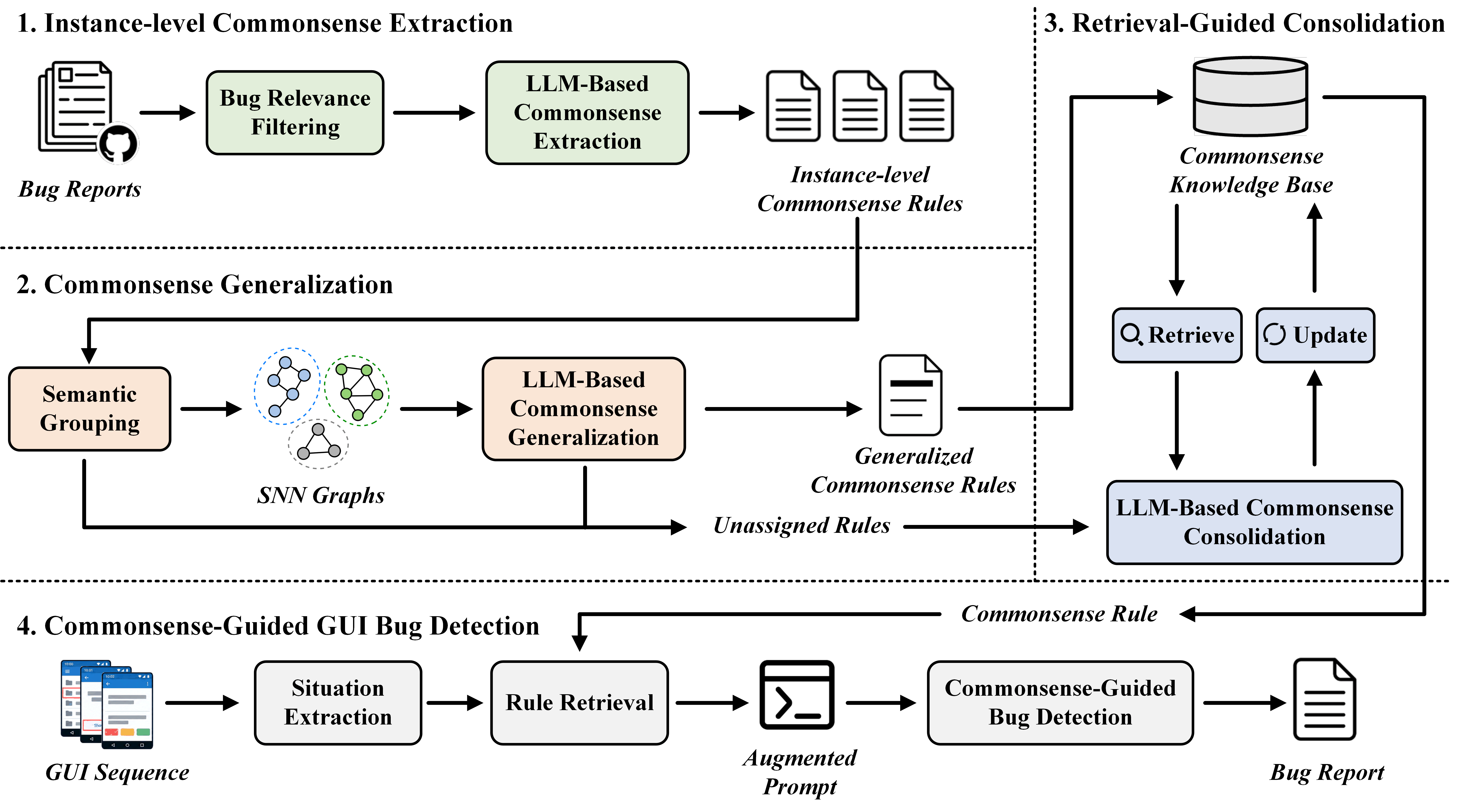}
    \end{tcolorbox}
    \caption{Overview of \toolname.}
    \label{fig:overview}
    \vspace{-0.5cm}
\end{figure*}

\subsection{Overview}
Figure~\ref{fig:overview} presents an overview of our approach.
We first construct a reusable testing commonsense knowledge base from bug reports of open-source Android apps through three stages: instance-level commonsense extraction, commonsense generalization, and retrieval-guided consolidation.
The resulting generalized commonsense rules are then retrieved according to test situations observed in mobile app executions and provided as external behavioral knowledge to existing GUI bug-detection techniques. 
Overall, our approach consists of the following four stages:

\begin{itemize}[leftmargin=0.65cm]
    \item \textbf{Instance-level commonsense extraction.} \emph{Bug Relevance Filtering} first identifies genuine functional bug reports from the collected issues. \emph{LLM-Based Commonsense Extraction} then analyzes each retained report and extracts an instance-level commonsense rule that captures its situation, applicability conditions, and the violated commonsense rule while removing unnecessary app-specific details.

    \item \textbf{Commonsense generalization.} \emph{Semantic Grouping} organizes potentially related instance-level commonsense rules into candidate groups based on their behavioral semantics. \emph{LLM-Based Commonsense Generalization} then identifies the shared behavioral expectation within each group and constructs generalized commonsense rules while retaining meaningful context-specific differences. It further reconciles related rules across group boundaries to recover semantic relations missed during the initial grouping.

    \item \textbf{Retrieval-guided consolidation.} \emph{LLM-Based Commonsense Consolidation} revisits instance-level commonsense rules that remain unassigned after generalization. For each rule, it retrieves relevant generalized commonsense rules and uses an LLM to determine whether to integrate it into an existing generalized rule or establish a new one.

    \item \textbf{Commonsense-guided GUI bug detection.} \emph{Commonsense-Guided GUI Bug Detection} extracts test situations from a GUI execution, retrieves relevant generalized commonsense rules, and provides them as external behavioral knowledge to an existing GUI bug detector together with the original execution evidence.
\end{itemize}

\subsection{Bug Relevance Filtering}

Our goal in this action is to obtain a broad yet reliable set of real-world bug reports from which testing commonsense can later be extracted. A key consideration is that \emph{bug relevance} and \emph{commonsense relevance} are different questions. At this point, we only ask whether an issue describes a concrete software failure within the scope of our study; we make no judgment about whether that failure violates commonsense. Keeping the two decisions separate avoids biasing the candidate set toward reports whose commonsense implications are already apparent, and allows the subsequent extraction action to assess all retained failures under the same criteria.

We adapt the repository and issue selection procedure of Fan et al.~\cite{fan2025commonsense}. We first use repository- and issue-level signals to narrow the search space. We retain closed Android issues with bug-related evidence, such as labels, issue types, or bug-indicative terms, and favor reports linked to subsequent fixes. We also remove clearly irrelevant cases, including pull requests, duplicates, empty reports, and crash-only failures. This initial filtering removes obvious noise while retaining a broad set of plausible functional bugs.
Issue metadata alone, however, is often insufficient to distinguish genuine bugs from feature requests, enhancements, questions, and other repository discussions. We therefore also adopt the LLM-based issue-screening strategy of Fan et al.~\cite{fan2025commonsense}. Given the title, body, and attached images of each candidate issue, the model classifies its issue type, and only reports identified as bugs are retained.

The resulting set contains concrete functional failures, but not necessarily commonsense violations. Whether a retained report provides sufficient evidence for an \emph{instance-level commonsense rule} is determined independently in the subsequent \emph{LLM-Based Commonsense Extraction} action. Detailed filtering criteria and dataset statistics are reported in Section~\ref{sec:rq1}.

\subsection{LLM-Based Commonsense Extraction}
After bug relevance filtering, each retained report describes a concrete software failure, but not every failure reveals reusable testing commonsense. The underlying expectation may be implicit, application-specific, or unsupported by the available evidence. We therefore ask whether the report supports a behavioral expectation that remains meaningful beyond the source application.

To guide this judgment, we draw on prior analyses of commonsense in philosophy, sociology, and artificial intelligence, which characterize it as situated, normally taken for granted, and shared among members of a relevant population~\cite{schutz1953commonsense,berger1966social,davis2015commonsense,brachman2022science,whiting2024framework,qasemi2022paco}.
Given the title, body, and attached images of a bug report, the LLM identifies the relevant usage situation, contrasts the observed behavior with the implied expectation, and determines whether their mismatch provides sufficient evidence for a commonsense violation. Candidates relying on project-specific implementation details, specialized business rules, subjective preferences, or unsupported assumptions are rejected.
For each accepted report, the model produces an \emph{instance-level commonsense rule} 
$u=\langle p,d,s,r,A,e\rangle$ 
where $p$ denotes the target population, $d$ the software domain, $s$ the situation, $r$ the violated commonsense rule, $A$ a list of applicability conditions, and $e$ a contextual explanation linking the rule to the reported failure. The situation and rule capture the reusable behavioral semantics, while the remaining fields preserve the scope and source context needed to interpret the expectation. App-specific details are removed unless they are necessary to preserve its meaning or applicability.

This representation also separates the shared behavioral expectation from the conditions under which it applies. The former supports semantic grouping, while the latter remains available for deciding whether related instance-level rules can be safely generalized and which context-specific requirements should be retained. Reports without sufficient evidence for a commonsense violation yield no instance-level rule.

\subsection{Semantic Grouping}
\label{sec:semantic-grouping}

Instance-level commonsense rules are extracted independently from individual bug reports. Consequently, rules expressing the same underlying expectation may differ substantially in wording, software context, or level of specificity. Directly comparing every pair with an LLM would require a large number of semantic judgments and quickly become impractical as the knowledge base grows. We therefore first narrow the comparison space by constructing candidate groups of rules that are likely to be semantically related, while leaving the final decision of whether they should be generalized together to the LLM.

For each instance-level commonsense rule $u_i$, we construct its semantic representation from its \emph{situation} and \emph{commonsense rule}, which capture where the expectation applies and what behavior is expected. We first retrieve candidate neighbors using cosine similarity and then apply a semantic reranker, retaining the top-$k$ neighbors as $N_k(i)$. 
Inspired by an existing SNN-based graph construction using $k=30$~\cite{korsunsky2019fast}, we set $k=30$ as the neighborhood size in our implementation.
This two-stage retrieval provides an efficient initial search while emphasizing similarity in behavioral semantics rather than surface overlap in application names, UI objects, or domain-specific terms.

Pairwise similarity alone, however, may still connect rules that mention similar operations but encode different expectations. We therefore construct a Shared Nearest Neighbor (SNN) graph~\cite{jarvis1973clustering,ertoz2003finding}, where two rules are related according to the overlap of their local semantic neighborhoods. For $u_i$ and $u_j$, we define  $
    c_{ij}=\left|N_k(i)\cap N_k(j)\right|$. 
An edge is created when $c_{ij}$ reaches a predefined threshold, and its weight is the Jaccard similarity between the two neighborhoods:
\begin{equation}
    w_{ij}
    =
    \frac{\left|N_k(i)\cap N_k(j)\right|}
         {\left|N_k(i)\cup N_k(j)\right|}
    =
    \frac{c_{ij}}{2k-c_{ij}}.
\end{equation}

Unlike directly thresholding pairwise cosine similarity, SNN favors rules that are embedded in similar local semantic neighborhoods. We use the graph only to identify rules worth examining together; an edge does not imply that the connected rules necessarily share the same underlying commonsense expectation.
We apply weighted Louvain community detection~\cite{blondel2008fast} to obtain coarse candidate communities from the SNN graph. When a community exceeds the maximum size that can be reliably processed in a single LLM call, we further partition its induced subgraph using weighted Leiden clustering~\cite{traag2019louvain} until all candidate groups satisfy the size limit. This refinement is introduced for tractable LLM reasoning rather than to assert that the resulting subcommunities are semantically independent.
The resulting communities serve only as manageable comparison spaces, not final commonsense classes. Multi-rule communities are passed to LLM-based generalization, whereas isolated rules are retained for consolidation. Relations missed because of neighborhood truncation or graph partitioning are revisited in subsequent generalization and consolidation stages.

\subsection{LLM-Based Commonsense Generalization}
\label{sec:commonsense-generalization}
Semantic grouping narrows the comparison space, but semantic proximity alone does not imply that a set of instance-level rules can be represented by the same commonsense expectation. Rules originating from different bug reports may describe the same behavioral principle under different situations or at different levels of specificity. Treating them independently would preserve substantial redundancy, whereas merging them solely because they appear similar could erase distinctions that determine when an expectation actually applies. The goal of this stage is therefore not simple deduplication, but to recover the behavioral semantics that are genuinely shared while preserving differences that remain meaningful in particular contexts.

For each candidate group, we provide the original instance-level commonsense rules to the LLM and ask it to identify subsets that can be explained by the same underlying behavioral expectation. Each compatible subset is then generalized into a \emph{generalized commonsense rule} that captures the situation and expected behavior supported across its instances. Notably, the model is not required to generalize all instances into the same rule. When some instances introduce additional situational constraints or behavioral requirements, these semantics are retained as \emph{context-specific refinements} rather than being promoted to the shared rule. Likewise, if a candidate group contains multiple distinct expectations, the model may produce multiple generalized rules or leave incompatible instances unassigned. We retain the supporting instance-level rules for each generalized rule, preserving its connection to the original evidence.

This first round of generalization, however, is necessarily constrained by the candidate groups produced in the preceding stage. Neighborhood truncation may prevent semantically compatible rules from entering the same group, while large SNN communities may be deliberately partitioned to keep LLM reasoning tractable. We therefore perform a second, cross-group reconciliation step. We retrieve semantically similar provisional generalized rules and use the LLM to identify those that may represent the same underlying expectation despite having been constructed from different groups. For each such set, we return to their supporting instance-level rules and perform generalization again over the combined evidence.

Revisiting the original instances is important: directly merging provisional generalized rules would make an already generalized representation the input to another generalization step, potentially compounding information loss. By instead returning to the source instance-level rules, the model can reconsider boundaries introduced by the initial grouping while preserving the semantic evidence needed to distinguish shared expectations from context-specific differences.

The result is a set of generalized commonsense rules, each linked to its supporting instance-level rules and any retained context-specific refinements. Instance-level rules that remain unassigned after both within-group generalization and cross-group reconciliation are passed to the subsequent consolidation stage.

\subsection{LLM-Based Commonsense Consolidation}
\label{sec:commonsense-consolidation}
The preceding grouping and generalization stages deliberately favor precision over coverage: when an instance-level commonsense rule cannot be reliably generalized with others, we leave it unassigned rather than forcing an uncertain relation. This conservative strategy avoids incorrect generalization, but it also leaves some related rules separated. Such separation may result from the limited neighborhoods used during semantic grouping or from graph partitioning, rather than from a genuine semantic difference. More importantly, after the preceding stages have constructed a set of generalized commonsense rules, these previously unassigned instances can be reconsidered against a richer body of knowledge. We therefore perform a final consolidation step to determine whether they can now be integrated into the knowledge base.

For each unassigned rule $u$, we retrieve a small set of semantically relevant generalized commonsense rules. A generalized rule may capture a shared expectation while retaining more specific situations as context-specific refinements. Considering only the generalized statement could therefore miss an instance that is closely related to one of these more specific cases. We consequently compare $u$ with both the generalized rule and its retained refinements. Let $\mathcal{R}(g)$ denote the corresponding representations associated with a generalized rule $g$. We define
$\operatorname{score}(u,g)=\max_{x\in\mathcal{R}(g)}
\cos\!\left(\mathbf{z}(u),\mathbf{z}(x)\right)$,
where $\mathbf{z}(\cdot)$ denotes the semantic representation constructed from the situation and commonsense rule. The maximum similarity allows $g$ to be retrieved when $u$ matches either its shared expectation or a more specific context already retained by the rule. As before, similarity only narrows the candidates considered by the LLM; it does not determine whether two rules should be combined.

Given an unassigned rule and the retrieved candidates, the LLM determines whether the rule is already covered by an existing generalized rule, expresses the same underlying expectation but contributes an additional context-specific refinement, or represents a distinct expectation. In the first two cases, we return to all supporting instance-level rules of the matched generalized rule and generalize them together with the new instance. This is important because directly modifying the current generalized statement would make an earlier generalization the basis for the next one. Returning to the original instances instead allows the shared expectation and its refinements to be reconsidered against the full supporting evidence. If no candidate is compatible, the unassigned instance forms a new generalized commonsense rule.

We process the remaining rules sequentially against the evolving knowledge base. After each decision, the updated or newly formed generalized rule becomes available when processing subsequent instances. This allows relationships that were invisible during the initial grouping to emerge gradually: several rules may have appeared isolated when considered independently, yet once one of them establishes a generalized rule, later instances expressing the same expectation can retrieve it and be reconsidered accordingly. Consolidation thus complements the deliberately conservative earlier stages, recovering missed relationships without relaxing the requirement that every integration be supported by semantic judgment.

\subsection{Commonsense-Guided GUI Bug Detection}
\label{sec:commonsense-guided-detection}
The preceding stages remove unnecessary application-specific details so that the resulting commonsense can be reused across different software. Applying this knowledge to GUI bug detection poses the problem: the detector observes a concrete execution composed of app-specific operations and UI states, whereas the knowledge base describes reusable behavioral expectations. We bridge this gap through \emph{test situations}, which capture the interaction context needed for retrieval without prematurely inferring what the correct behavior should be.

Given a time-ordered sequence of GUI operations and screenshots, we use an LLM to identify one or more test situations. Rather than summarizing individual functions or replaying the operation sequence, each situation captures the relationships among consecutive operations and relevant state transitions, such as repeating an operation or continuing after a state change. App-specific details are omitted unless they are necessary to preserve these interaction semantics. Importantly, the extracted situation describes what interaction context is observed, rather than whether the behavior is correct; the expected behavior is supplied later by the retrieved commonsense.

Each test situation $s_q$ is then used to retrieve potentially relevant generalized commonsense rules. A generalized rule may be applicable through either its shared situation or a more specific situation retained in a context-specific refinement. We therefore define its similarity to $s_q$ as the strongest situation-level match,
$
\operatorname{sim}(s_q,g)=\max_{s\in\mathcal{S}(g)}
\cos\!\left(\mathbf{z}(s_q),\mathbf{z}(s)\right)
$, 
where $\mathcal{S}(g)$ contains the shared situation of $g$ together with the more specific situations retained in its context-specific refinements, and $\mathbf{z}(\cdot)$ denotes the semantic embedding. This first step efficiently retrieves a broad set of candidate rules, allowing a rule to be recalled through either its generalized situation or a more specific context that it already covers.
Cosine similarity alone, however, may still favor rules with superficially similar interaction contexts while overlooking differences in their underlying behavioral semantics. We therefore apply a semantic reranker to the retrieved candidates and retain the highest-ranked generalized rules as the commonsense supplied to the downstream detector.

Finally, we provide the reranked generalized commonsense rules to the existing GUI bug detector together with its original execution evidence, while leaving the detector's original workflow unchanged. The retrieved rules serve as candidate behavioral expectations rather than bug judgments: the detector remains responsible for determining whether a rule applies to the observed execution and whether the execution violates it. In this way, the knowledge base supplies behavioral expectations that may not be explicit in the execution itself without replacing the detector's original reasoning process.

\section{Evaluation}
\label{section:evaluation}
\subsection{Research Questions}

We design our evaluation to investigate the following research questions: 

\begin{itemize}[leftmargin=0.65cm]
    \item \textbf{RQ1: Commonsense Extraction.}
    How accurately can \toolname extract testing commonsense from mobile app bug reports?

    \item \textbf{RQ2: Downstream Effectiveness.}
    To what extent does the automatically mined testing commonsense improve functional bug detection?

    \item \textbf{RQ3: Construction Efficiency.}
    How efficiently can \toolname construct testing commonsense at scale?

    \item \textbf{RQ4: Effect of Generalization.}
    To what extent does commonsense generalization improve the effectiveness of the mined rules for downstream functional bug detection?
\end{itemize}

\subsection{RQ1: Commonsense Extraction }
\label{sec:rq1}
\subsubsection{Process}
\textcolor{black}{We construct the input corpus from two sources: a publicly available yet relatively small dataset~\cite{fan2025commonsense}, and real-world GitHub issues. Notably, at this stage  we only identify genuine software bugs whereas whether a report reflects a commonsense violation is determined separately during instance-level commonsense extraction.}
\textcolor{black}{For the GitHub corpus, we queried the GitHub Repository Search API for public, non-archived repositories tagged with \texttt{android-app} and having at least 20 stars and 10 forks. This search returned 715 repositories, which formed our candidate project set. For each repository, we then retrieved closed issues in descending order of their last update time, scanning at most five pages with 100 issues per page, i.e., up to 500 of the most recently updated closed issues per repository. In total, this process yielded 59,802 issues. 
We then retained issues whose issue type was marked as \texttt{Bug}, excluded those with rejection labels such as \texttt{invalid}, \texttt{wontfix}, \texttt{cannot reproduce}, \texttt{works as intended}, and \texttt{stale}, and required each remaining issue to be linked to both a pull request and a commit as evidence of an associated fix. To avoid overlap with the dataset of Fan et al.~\cite{fan2025commonsense}, we excluded issues included in their released corpus, leaving 2,218 candidate issues. 
We then applied an LLM-based semantic filtering step to distinguish
genuine bug reports from other issue types, retaining 1,926 reports. We then incorporated 2,708 usable reports from Fan et al.~\cite{fan2025commonsense}, resulting in a final non-overlapping corpus of 4,634 bug reports for instance-level commonsense judgment and extraction.}

\textcolor{black}{We use different models across the construction stages according to their input modalities and computational requirements.
For bug-report filtering and instance-level commonsense extraction, we use \texttt{Gemini-3.1-Pro}~\cite{gemini31pro}, as these stages require joint reasoning over report titles, textual descriptions, and attached images.
The model first determines whether a report provides sufficient evidence for a commonsense violation and, when it does, extracts the corresponding instance-level commonsense rule.
For commonsense generalization and consolidation, we use \texttt{DeepSeek-V4-Flash}~\cite{deepseekV4Flash0731}, since these stages operate on structured textual rules and require repeated semantic comparison and generalization at scale.
For semantic retrieval throughout knowledge construction, we use
\texttt{Qwen-Text-Embedding-V4}~\cite{qwenEmbeddingV4} to encode rule representations and \texttt{Qwen3-Rerank}~\cite{qwen3Rerank} to rerank the initially retrieved candidates.
The same embedding--reranking configuration is used wherever semantic retrieval is required, including semantic grouping, cross-group reconciliation, and commonsense consolidation.
We set the temperature to 0 for all LLM calls to reduce randomness and improve the reproducibility of the constructed knowledge base.}

To assess the quality of the automatically constructed testing commonsense, two human experts with at least seven years of experience in software testing independently conducted a manual evaluation. 
We randomly sampled 302 rules from the 1,399 generalized commonsense rules produced by our approach, using a 95\% confidence level and a 5\% margin of error. 
These sampled rules are supported by 848 instance-level commonsense rules in total. 
We assess the quality of the constructed testing commonsense along five dimensions using a five-point Likert scale~\cite{likert1932technique}, where higher scores indicate better quality:
\begin{itemize}[leftmargin=0.65cm]
    \item \emph{Situation Fidelity} measures how faithfully the extracted situation captures the operational or state context in which the reported behavior occurs.

    \item \emph{Rule Fidelity} measures how accurately the extracted instance-level commonsense rule reflects the behavioral expectation implied by the source bug report.

    \item \emph{Commonsense Validity} evaluates whether a rule expresses
    a behavioral expectation generally shared by the relevant user
    population within its applicable software or interaction context,
    without relying on application-specific documentation, implementation
    details, or specialized domain knowledge. We assess this dimension
    separately for instance-level commonsense rules and generalized
    commonsense rules. 

    \item \emph{Grouping Coherence} evaluates whether the instance-level commonsense rules associated with the same generalized commonsense rule express a coherent underlying behavioral expectation.

    \item \emph{Generalization Fidelity} evaluates whether the generalized commonsense rule faithfully captures the behavioral semantics shared by its supporting instance-level commonsense rules. 
\end{itemize}

The two human experts independently rated all sampled cases using predefined
evaluation guidelines. Each assessment used only the evidence required
for its objective, with later-stage outputs withheld when evaluating
earlier-stage results. After independent scoring, the human experts jointly
reviewed disagreements and discussed ambiguities in the evaluation
criteria. We calculated inter-rater agreement using the ratings before discussion.
Exact agreement reached 88.93\% (95\% CI: 87.5\%--90.3\%).
Quadratic weighted Cohen's kappa was 0.75 (95\% CI: 0.71--0.78), and Gwet's AC1 was 0.88 (95\% CI: 0.864--0.895), indicating strong agreement.

To complement the quality assessment, we compare our instance-level
rules with the manually summarized commonsense principles of
Fan et al.~\cite{fan2025commonsense} on overlapping sampled reports.
Reports annotated as commonsense violations enable direct rule
comparison, whereas those annotated otherwise allow us to examine
potentially overlooked commonsense.
For the direct comparison, two experts independently evaluated
the manual and automatically extracted rules from each report.
They received the source report and two anonymously labeled rules
in randomized order. Based on support from the report, fidelity to
the underlying behavioral expectation, and appropriateness of
abstraction, they selected the better rule or judged the pair
comparable. Disagreements were subsequently resolved through
discussion.
Inter-rater agreement was computed before discussion. Observed
agreement reached 85.79\% (95\% CI: 80.33\%--90.71\%), with
Cohen's $\kappa$ of 0.73 (95\% CI: 0.65--0.81) and Gwet's AC1
of 0.81 (95\% CI: 0.73--0.88), indicating strong agreement.

\subsubsection{Results and Analysis}

\begin{table}[t]
\centering
\small
\caption{Evaluation results.}
\label{tab:rq1_statistics}
\begin{tabular}{llr}
\toprule
\textbf{Input/Output} & \textbf{Item} & \textbf{Value} \\
\midrule

\multirow{3}{*}{\begin{tabular}[c]{@{}l@{}}Leveraged \\Bug Reports\end{tabular}}
& \# GitHub bug reports & 1,926 \\
& \# Bug reports from the public dataset & 2,708 \\
& \# Total bug reports as input to the approach & \textbf{4,634} \\
\midrule

\multirow{2}{*}{\begin{tabular}[c]{@{}l@{}}Generated \\Commonsense Rules\end{tabular}}
& \# Extracted instance-level commonsense rules & 3,708 \\
& \# Resulting generalized commonsense rules & \textbf{1,399} \\
\bottomrule
\end{tabular}
\end{table}

\textcolor{black}{As shown in Table~\ref{tab:rq1_statistics}, our approach processes 4,634 real-world bug reports collected from both GitHub and a public dataset and extracts 3,708 instance-level commonsense rules. These rules capture behavioral expectations grounded in individual bug reports and serve as the intermediate representations for subsequent abstraction.
The instance-level rules are then semantically grouped, generalized, and consolidated into 1,399 generalized commonsense rules. This process transforms dispersed, report-specific behavioral knowledge into a substantially more compact and reusable knowledge base, while retaining distinctions that are important for downstream matching and instantiation. Overall, the results demonstrate that our pipeline can systematically organize behavioral knowledge scattered across large collections of bug reports into reusable commonsense rules for mobile app testing.}

Overall, the human evaluation shows that our approach constructs
high-quality testing commonsense at both the instance and generalized
levels: the extracted rules faithfully preserve report-grounded
behavioral expectations and their contexts, the generalized rules
capture shared semantics across reports, and both are largely judged
to represent valid testing commonsense. Table~\ref{tab:rq1_ratings}
further details these findings across five evaluation dimensions,
with \emph{Commonsense Validity} assessed at both levels:  
\begin{itemize}[leftmargin=0.65cm]
    \item \textbf{Instance-level extraction faithfully captures
    behavioral expectations and their usage contexts.}
    \emph{Situation Fidelity} and \emph{Rule Fidelity} achieve mean
    scores of 4.96 and 4.95, respectively, with all ratings being
    Good or Excellent. The consistently high ratings across both
    dimensions indicate that extraction preserves not only what
    behavior is expected, but also the operational or state context
    in which that expectation applies. 
    \item \textbf{Cross-report generalization produces semantically
coherent and faithful abstractions.}
\emph{Grouping Coherence} and \emph{Generalization Fidelity}
achieve mean scores of 4.97 and 4.93, with 99.5\% and 98.2\%
of the ratings being Good or Excellent, respectively.
Together, these assessments indicate that supporting instances
express compatible expectations and that generalized rules
faithfully capture their shared meaning. The results therefore
support consolidating different report-specific manifestations
into common behavioral expectations while keeping the resulting
abstractions grounded in their supporting evidence.

\item \textbf{The constructed rules exhibit high commonsense
validity at both levels.}
\emph{Commonsense Validity} achieves mean scores of 4.44 for
instance-level rules and 4.45 for generalized rules, with 92.9\%
and 90.2\% of the ratings being Good or Excellent, respectively.
Beyond fidelity to source reports, these ratings indicate that
the rules are generally judged to express expectations shared
by the relevant users within applicable contexts, rather than
requiring application-specific or specialized knowledge.
The favorable assessments at both levels support the acquisition
of testing commonsense, not merely the abstraction of requirements
common to multiple reports.
\end{itemize}

\begin{table}[t]
    \centering
    \caption{Human ratings of instance-level commonsense extraction and commonsense generalization.}
    \label{tab:rq1_ratings}
    \small
    \setlength{\tabcolsep}{5pt}

    \begin{tabular}{lccccccc}
        \toprule
        \multirow{2}{*}{\textbf{Dimension}} &
        \multicolumn{5}{c}{\textbf{Rating score (\%)}} &
        \multirow{2}{*}{\textbf{4-5 (\%)}} &
        \multirow{2}{*}{\textbf{Mean}} \\
        \cmidrule(lr){2-6}
        &
        \shortstack{\textbf{1}\\\scriptsize Very Poor} &
        \shortstack{\textbf{2}\\\scriptsize Poor} &
        \shortstack{\textbf{3}\\\scriptsize Fair} &
        \shortstack{\textbf{4}\\\scriptsize Good} &
        \shortstack{\textbf{5}\\\scriptsize Excellent} &
        & \\
        \midrule

        Situation Fidelity
        & 0.0 & 0.0 & 0.0 & 4.0 & 96.0 & 100 & 4.96 \\

        Rule Fidelity
        & 0.0 & 0.0 & 0.0 & 4.8 & 95.2 & 100 & 4.95 \\

        Commonsense Validity
        & & & & & & & \\[-2pt]

        \hspace{1.5em}{\footnotesize\textit{Instance-level commonsense rules}}
        & 0.0 & 0.0 & 7.1 & 41.6 & 51.3 & 92.9 & 4.44 \\

        \hspace{1.5em}{\footnotesize\textit{Generalized commonsense rules}}
        & 0.0 & 0.0 & 9.8 & 35.9 & 54.3 & 90.2 & 4.45 \\
        Grouping Coherence
        & 0.0 & 0.3 & 0.2 & 2.2 & 97.4 & 99.5 & 4.97 \\

        Generalization Fidelity
        & 0.0 & 0.3 & 1.5 & 3.0 & 95.2 & 98.2 & 4.93 \\

        \bottomrule
    \end{tabular}
\end{table}

{The comparison with manual annotations reveals two advantages
of our approach: it produces higher-quality commonsense rules in most
direct comparisons and identifies additional reusable expectations
missed by human experts.} 
For the 183 reports in which both our approach and
Fan et al.~\cite{fan2025commonsense} identify commonsense, the two
annotators prefer our automatically extracted rules over the manually
identified principles in 62.84\% and 63.39\% of cases, respectively.
Our approach also extracts commonsense rules from 323 reports that were
originally annotated as not involving commonsense. 
A separate evaluation of these disagreement cases shows that all extracted
rules receive Good or Excellent ratings for both \emph{Situation Fidelity}
and \emph{Rule Fidelity}, while 90.1\% are also rated Good or Excellent for
\emph{Commonsense Validity}. These results provide strong evidence that
the additional rules are generally high-quality testing commonsense. 
We further illustrate the disagreements with two examples. The first is GnuCash Android
issue~\#620~\cite{gnucash620} where saving an edited account unexpectedly removes its existing color property: ``\textit{When an account is edited, its color is lost.}'' Fan et al. summarize the 
violated commonsense rule as ``\textit{Save button should work},'' whereas our rule states
that ``\textit{saving edits to a record should not alter or remove existing
properties that were not modified by the user.}'' Rather than merely
identifying the malfunctioning function, our rule specifies the
common expectation that saving edits should preserve unmodified
properties, resulting in a more preferred commonsense rule.  
\textcolor{black}{The second Android example illustrates how our approach can recover
meaningful testing commonsense that was overlooked in prior manual
analysis~\cite{fan2025commonsense}. In issue~\#14069~\cite{ppsspp14069}, without software rendering,
the mini-map updates for north--south movement but remains stale during
east--west movement, causing the player's displayed position to become
incorrect. Our approach extracts the rule ``\textit{A real-time position indicator
should update to reflect the new position whenever the tracked entity
moves.}'' Although this report was not identified as commonsense-related
in the prior manual analysis~\cite{fan2025commonsense}, the extracted rule captures a clear and
reusable behavioral expectation.}

\begin{paperbox}{RQ1}
\toolname can automatically extract and generalize high-quality,
reusable testing commonsense from mobile app bug reports, demonstrating
the feasibility of scalable commonsense construction for mobile app testing.
\end{paperbox}

\subsection{RQ2: Downstream Effectiveness}
\subsubsection{Benchmarks for Bug Detection}
We evaluate the studied approaches on two publicly available Android bug benchmarks, \emph{RegDroid}~\cite{xiong2023empirical} and \emph{Odin}~\cite{wang2022detecting}. Both benchmarks contain real-world functional bugs accompanied by bug descriptions and reproduction information, making it possible to exercise the reported faulty behaviors in practice.
To construct a reliable evaluation set, we manually reproduced each candidate bug in its corresponding application and execution environment by following the original bug description and reproduction instructions. For every successfully reproduced bug, we recorded the complete sequence of user interactions leading to the faulty behavior and used it as the corresponding test case. We then re-executed each test case to verify that the reported failure could be reproduced consistently. Bugs that could not be reliably reproduced, for example because they depended on unavailable external services or hardware devices, were excluded from the evaluation.
This process yields 151 reproducible functional bugs from 14 Android applications. The validated test cases are subsequently replayed to generate the app executions on which we evaluate the effectiveness of commonsense-based test oracles.

To prevent information leakage between commonsense construction and oracle evaluation, we strictly separate the two datasets. Specifically, all 151 evaluation bugs are excluded from the bug-report corpus before instance-level commonsense extraction and cross-report abstraction. Consequently, neither the evaluation bugs nor any commonsense rules directly derived from them can enter the knowledge base used for evaluation.

\subsubsection{Baselines for Bug Detection}
We select three baselines, \textsc{VisionDroid}~\cite{Liu25Seeing}, \textsc{KuiTest}~\cite{Hu25KuiTest}, and \textsc{VanillaMLLM}. \textsc{VisionDroid} and \textsc{KuiTest} are existing MLLM-based techniques for detecting functional bugs in mobile app executions. We additionally include \textsc{VanillaMLLM} as a model-only baseline, which directly provides the app execution information to an MLLM and asks it to determine whether the execution contains a functional bug, without introducing additional testing knowledge or task-specific oracle mechanisms. \textsc{VisionDroid} and \textsc{KuiTest} therefore allow us to examine whether the mined commonsense can enhance existing MLLM-based mobile testing techniques, while \textsc{VanillaMLLM} isolates its effect on direct MLLM-based bug detection. Together, the three baselines cover both established testing pipelines and a minimal MLLM-based oracle.
To ensure a fair comparison, we standardize the MLLM backbone across all baselines. Specifically, we replace the original MLLM in \textsc{VisionDroid} and \textsc{KuiTest} with the model used in each corresponding experiment, while keeping the remaining components and workflow of each technique unchanged.

We conduct the evaluation with two MLLMs, \texttt{Gemini-3.1-Pro}~\cite{gemini31pro} and \texttt{Qwen3.7-Plus}~\cite{qwen37plus}. Both models support multimodal reasoning over textual and visual inputs, which is necessary for analyzing mobile app executions containing interaction traces and GUI screenshots. We use \texttt{Gemini-3.1-Pro} as the primary backbone because of its multimodal reasoning capability and support for long-context inputs, which allows execution information spanning multiple interaction steps to be analyzed jointly. We additionally use \texttt{Qwen3.7-Plus} as an independently developed model from a different model family, with visual understanding and GUI-oriented capabilities suitable for mobile app execution analysis. Evaluating both models allows us to examine whether the benefit of the mined commonsense is consistent across different MLLM backbones rather than specific to a single model. 

\begin{table*}[t]
\centering
\caption{Bug-detection performance with and without testing commonsense.}
\label{tab:effectiveness}
\small

\begin{tabularx}{0.95\textwidth}{
    ll
    >{\centering\arraybackslash}p{0.14\textwidth}
    CCCCC
}
\toprule
\textbf{LLM} &
\textbf{Approach} &
\textbf{Setting} &
\textbf{TP} &
\textbf{FP} &
\textbf{Precision} &
\textbf{Recall} &
\textbf{F1} \\
\midrule

\multirow{9}{*}{Gemini}

& \multirow{3}{*}{\textsc{VisionDroid}}
& Original
& 116 & 14 & 89\% & 77\% & 83\% \\[-1pt]
&
& Enhanced
& \textbf{132} & \textbf{8} & \textbf{94\%} & \textbf{87\%} & \textbf{91\%} \\[-1pt]
&
& \cellcolor{gray!12}\textit{Improvement}
& \cellcolor{gray!12}\textit{+16}
& \cellcolor{gray!12}\textit{$-6$}
& \cellcolor{gray!12}\textit{+5\,pp}
& \cellcolor{gray!12}\textit{+10\,pp}
& \cellcolor{gray!12}\textit{+8\,pp} \\

\cmidrule(l){2-8}

& \multirow{3}{*}{\textsc{KuiTest}}
& Original
& 48 & 41 & 54\% & 32\% & 40\% \\[-1pt]
&
& Enhanced
& \textbf{94} & \textbf{32} & \textbf{75\%} & \textbf{62\%} & \textbf{68\%} \\[-1pt]
&
& \cellcolor{gray!12}\textit{Improvement}
& \cellcolor{gray!12}\textit{+46}
& \cellcolor{gray!12}\textit{$-9$}
& \cellcolor{gray!12}\textit{+21\,pp}
& \cellcolor{gray!12}\textit{+30\,pp}
& \cellcolor{gray!12}\textit{+28\,pp} \\

\cmidrule(l){2-8}

& \multirow{3}{*}{\textsc{VanillaMLLM}}
& Original
& 110 & 23 & 83\% & 73\% & 77\% \\[-1pt]
&
& Enhanced
& \textbf{122} & \textbf{14} & \textbf{90\%} & \textbf{81\%} & \textbf{85\%} \\[-1pt]
&
& \cellcolor{gray!12}\textit{Improvement}
& \cellcolor{gray!12}\textit{+12}
& \cellcolor{gray!12}\textit{$-9$}
& \cellcolor{gray!12}\textit{+7\,pp}
& \cellcolor{gray!12}\textit{+8\,pp}
& \cellcolor{gray!12}\textit{+8\,pp} \\

\midrule

\multirow{9}{*}{Qwen}

& \multirow{3}{*}{\textsc{VisionDroid}}
& Original
& 110 & 22 & 83\% & 73\% & 78\% \\[-1pt]
&
& Enhanced
& \textbf{128} & \textbf{11} & \textbf{92\%} & \textbf{85\%} & \textbf{88\%} \\[-1pt]
&
& \cellcolor{gray!12}\textit{Improvement}
& \cellcolor{gray!12}\textit{+18}
& \cellcolor{gray!12}\textit{$-11$}
& \cellcolor{gray!12}\textit{+9\,pp}
& \cellcolor{gray!12}\textit{+12\,pp}
& \cellcolor{gray!12}\textit{+10\,pp} \\

\cmidrule(l){2-8}

& \multirow{3}{*}{\textsc{KuiTest}}
& Original
& 40 & 44 & 48\% & 26\% & 34\% \\[-1pt]
&
& Enhanced
& \textbf{61} & \textbf{31} & \textbf{66\%} & \textbf{40\%} & \textbf{50\%} \\[-1pt]
&
& \cellcolor{gray!12}\textit{Improvement}
& \cellcolor{gray!12}\textit{+21}
& \cellcolor{gray!12}\textit{$-13$}
& \cellcolor{gray!12}\textit{+18\,pp}
& \cellcolor{gray!12}\textit{+14\,pp}
& \cellcolor{gray!12}\textit{+16\,pp} \\

\cmidrule(l){2-8}

& \multirow{3}{*}{\textsc{VanillaMLLM}}
& Original
& 107 & 32 & 77\% & 71\% & 74\% \\[-1pt]
&
& Enhanced
& \textbf{121} & \textbf{19} & \textbf{86\%} & \textbf{80\%} & \textbf{83\%} \\[-1pt]
&
& \cellcolor{gray!12}\textit{Improvement}
& \cellcolor{gray!12}\textit{+14}
& \cellcolor{gray!12}\textit{$-13$}
& \cellcolor{gray!12}\textit{+9\,pp}
& \cellcolor{gray!12}\textit{+9\,pp}
& \cellcolor{gray!12}\textit{+9\,pp} \\

\bottomrule
\end{tabularx}
\end{table*}

\subsubsection{Evaluation Metrics}
We evaluate bug-detection effectiveness using \emph{Precision}, \emph{Recall}, \emph{F1-score}, and the number of correctly detected bugs, all computed at the level of distinct ground-truth bugs. A report is counted as a true positive (TP) only if it correctly identifies and characterizes the ground-truth functional bug in \emph{RegDroid} or \emph{Odin}. Reports that do not correspond to the ground-truth bug, including false alarms on normal behavior, are counted as false positives (FP), while reproduced ground-truth bugs not correctly identified by the oracle are counted as false negatives (FN). This criterion requires the oracle to identify the actual faulty behavior rather than merely flagging an execution as suspicious.

\subsubsection{Process}
To evaluate the contribution of the mined testing commonsense, we compare each baseline in its original form with a commonsense-enhanced version. For each baseline and MLLM combination, both versions use the same underlying testing pipeline and MLLM backbone, and the only difference is that the enhanced version retrieves relevant rules from the fixed commonsense knowledge base and incorporates them into the prompt. This paired comparison allows us to directly quantify the effect of incorporating testing commonsense. 
We set the temperature to 0 for all MLLM calls, repeat each configuration three times to account for residual nondeterminism in model inference, and determine the final bug-detection result for each test execution by majority vote across the three runs.

\subsubsection{Results and Analysis}

Table~\ref{tab:effectiveness} compares the original versions of \textsc{VisionDroid}, \textsc{KuiTest}, and \textsc{VanillaMLLM} with their commonsense-enhanced counterparts (hereafter referred to as \emph{Enhanced}) under two MLLM backbones.  Overall, incorporating the mined
testing commonsense consistently improves bug-detection performance
across all six baseline--MLLM combinations. We make the following observations from Table~\ref{tab:effectiveness}:
\begin{itemize}[leftmargin=0.65cm]
    \item \textbf{Testing commonsense consistently expands bug-detection
    coverage across different oracle designs.}
    With \texttt{Gemini-3.1-Pro}, the number of correctly detected bugs increases
    from 116 to 132 for \textsc{VisionDroid}, from 48 to 94 for \textsc{KuiTest}, and from
    110 to 122 for \textsc{VanillaMLLM}. The corresponding recall improvements are
    0.10, 0.30, and 0.08, respectively. The same pattern holds with
    \texttt{Qwen3.7-Plus}, where the enhanced variants detect 18, 21, and 14
    additional bugs for \textsc{VisionDroid}, \textsc{KuiTest}, and \textsc{VanillaMLLM},
    respectively. Notably, the gains are observed for both
    task-specific testing pipelines and the direct MLLM baseline. This
    consistency suggests that the mined commonsense contributes
    behavioral expectations that are not already captured by an
    oracle architecture, but can complement multiple forms of
    MLLM-based bug detection.
   \item \textbf{The additional coverage is achieved without trading
precision for recall.}
A trivial way to increase recall is to report more behaviors as
suspicious, which would normally introduce additional false positives.
The commonsense-enhanced variants exhibit the opposite pattern:
true positives increase while false positives decrease in every
configuration. For example, under \texttt{Gemini-3.1-Pro}, \textsc{VisionDroid} detects
16 additional bugs while reducing false positives from 14 to 8, and
\textsc{KuiTest} detects 46 additional bugs while reducing false positives
from 41 to 32. Similar behavior is observed with \texttt{Qwen3.7-Plus}, where
false positives decrease by 11, 13, and 13 for \textsc{VisionDroid}, \textsc{KuiTest},
and \textsc{VanillaMLLM}, respectively. Consequently, both precision and recall
improve simultaneously, resulting in F1 gains ranging from 0.08 to
0.28 with \texttt{Gemini-3.1-Pro} and from 0.09 to 0.16 with \texttt{Qwen3.7-Plus}. 
One plausible explanation is that the retrieved commonsense provides
more explicit behavioral expectations for identifying bugs.
When such evidence is available, the MLLM can focus on behaviors that
clearly violate an expected rule rather than relying on weaker or
ambiguous anomaly cues, thereby avoiding some suspicious but
insufficiently supported candidates. This helps explain why commonsense
augmentation improves detection coverage while simultaneously reducing
false positives.

    \item \textbf{The benefit is particularly pronounced for weaker
    baseline oracles, while remaining evident for already strong ones.}
    \textsc{KuiTest} exhibits the largest improvement under both backbones. With
    \texttt{Gemini-3.1-Pro}, its true positives increase from 48 to 94 and its
    F1-score from 0.40 to 0.68; with \texttt{Qwen3.7-Plus}, the corresponding
    improvements are from 40 to 61 and from 0.34 to 0.50. In contrast,
    \textsc{VisionDroid} and \textsc{VanillaMLLM} start from substantially stronger original
    performance, yet still gain 12--18 additional true positives and
    improve their F1-scores by 0.08--0.10. This pattern suggests that the
    mined commonsense is most beneficial when the original oracle provides
    limited behavioral guidance, but still contributes complementary
    information even when the underlying detector is already relatively
    effective.

    \item \textbf{The improvement is robust to the choice of MLLM
    backbone.}
    Although \texttt{Gemini-3.1-Pro} and \texttt{Qwen3.7-Plus} yield different absolute
    performance, commonsense augmentation produces the same qualitative
    effect for every baseline: more true positives, fewer false positives,
    and higher precision, recall, and F1-score. The repeated improvement
    across two independently developed MLLMs reduces the likelihood that
    the observed gains arise from idiosyncrasies of a particular model.
    Instead, the results support the view that the performance improvement
    primarily stems from the behavioral knowledge supplied by
    the mined testing commonsense.
\end{itemize}

Taken together, these results show that automatically mined testing
commonsense provides complementary behavioral knowledge for existing MLLM-based mobile test oracles. It not only enables existing techniques to detect additional functional bugs that would otherwise be missed, but also improves the reliability of their judgments by reducing false positives, with consistent benefits across different oracle designs and MLLM backbones.

\begin{paperbox}{RQ2}
Automatically mined testing commonsense consistently improves functional bug detection across all evaluated baselines and MLLM backbones, yielding more true positives, fewer false positives, and F1 improvements of 8--28 percentage points.
\end{paperbox}

\subsection{RQ3: Construction Efficiency}

\begin{table}[t]
\centering
\small
\caption{Efficiency of testing-commonsense construction.}
\label{tab:efficiency}
\begin{tabular}{lrrr}
\toprule
\textbf{Processing Step} &
\textbf{Tokens} &
\textbf{Time (s)} &
\textbf{Cost (\$)} \\
\midrule

Report filtering
(per candidate report) &
2,160 & 4.04 & 0.0069 \\

Commonsense extraction
(per bug report) &
4,151 & 7.65 & 0.0166 \\

Commonsense generalization
(per candidate group) &
21,127 & 13.80 & 0.0120 \\

Commonsense consolidation
(per unassigned rule) &
15,705 & 22.97 & 0.0079 \\

\midrule

Full construction (total) &
66,670,026 &
98,460 &
113.72 \\

\multicolumn{3}{l}{\hspace{1.5em}\footnotesize\textit{Amortized cost per bug report}} &
0.0245 \\

\multicolumn{3}{l}{\hspace{1.5em}\footnotesize\textit{Amortized cost per generalized rule}} &
0.0813 \\

\bottomrule
\end{tabular}
\end{table}

\subsubsection{Process}

To evaluate the efficiency of commonsense knowledge-base construction,
we measure the token consumption, runtime, and monetary cost of its four
LLM-based operations: Bug Relevance Filtering, Commonsense Extraction,
Commonsense Generalization, and Commonsense Consolidation. Since these
operations process different units of input, we report their average
overhead per candidate report, bug report, candidate group, and
unassigned rule, respectively. We additionally report the average
construction cost per processed bug report and per resulting generalized
commonsense rule.

\subsubsection{Results and Analysis}

Table~\ref{tab:efficiency} summarizes the construction overhead.
Bug Relevance Filtering requires 2,160 tokens, 4.04 seconds, and
\$0.0069 per candidate report on average, while Commonsense Extraction
requires 4,151 tokens, 7.65 seconds, and \$0.0166 per bug report.
The more reasoning-intensive Generalization and Consolidation stages
consume 21,127 and 15,705 tokens per processing unit, respectively,
with average costs of \$0.0120 per candidate group and \$0.0079 per
unassigned rule. Overall, constructing the knowledge base incurs an average cost of
\$0.0245 per processed bug report and \$0.0813 per resulting generalized
commonsense rule. These results show that, despite the additional
semantic reasoning required for cross-report generalization and
consolidation, the overall computational and monetary overhead remains
manageable for processing thousands of real-world bug reports.

\begin{paperbox}{RQ3}
\toolname can efficiently construct testing commonsense at scale with manageable
runtime and monetary overhead in practice.
\end{paperbox}

\subsection{RQ4: Effect of Generalization}

\subsubsection{Process}

To assess the contribution of commonsense generalization, we conduct ablation studies across \textsc{VisionDroid}, \textsc{KuiTest}, and \textsc{VanillaMLLM}, using \texttt{Gemini-3.1-Pro}, our primary MLLM backbone, for all three approaches.
For each approach, the ablated setting retrieves directly from the 3,708 instance-level commonsense rules, whereas the generalized setting uses the commonsense knowledge base produced by our complete pipeline. 
All other configurations, including the test executions, retrieval settings, MLLM backbone, and the original bug-detection workflow of each approach, are kept unchanged. 
This controlled comparison isolates the effect of replacing independently extracted instance-level rules with generalized commonsense knowledge.

\begin{table}[t]
\centering
\caption{Effect of commonsense generalization across bug-detection approaches.}
\label{tab:ablation-generalization}
\small
\setlength{\tabcolsep}{4pt}
\begin{tabular}{llccccc}
\toprule
\textbf{Approach} &
\textbf{Setting} &
\textbf{TP} &
\textbf{FP} &
\textbf{Precision} &
\textbf{Recall} &
\textbf{F1} \\
\midrule

\multirow{2}{*}{\textsc{VisionDroid}}
& Instance-level & 127 & 13 & 90.71\% & 84.11\% & 87.29\% \\
& Generalized   & \textbf{132} & \textbf{8} &
\textbf{94.29\%} & \textbf{87.42\%} & \textbf{90.73\%} \\
\midrule

\multirow{2}{*}{\textsc{KuiTest}}
& Instance-level & 84 & 39 & 68.29\% & 55.63\% & 61.31\% \\
& Generalized   & \textbf{94} & \textbf{32} &
\textbf{74.60\%} & \textbf{62.25\%} & \textbf{67.87\%} \\
\midrule

\multirow{2}{*}{\textsc{VanillaMLLM}}
& Instance-level & 115 & 21 & 84.56\% & 76.16\% & 80.14\% \\
& Generalized   & \textbf{122} & \textbf{14} &
\textbf{89.71\%} & \textbf{80.79\%} & \textbf{85.02\%} \\

\bottomrule
\end{tabular}
\end{table}

\subsubsection{Results and Analysis}

As shown in Table~\ref{tab:ablation-generalization}, commonsense generalization consistently improves bug detection across all three approaches. Compared with using instance-level rules directly, generalization identifies 5, 10, and 7 additional functional bugs for \textsc{VisionDroid}, \textsc{KuiTest}, and \textsc{VanillaMLLM}, respectively, while reducing 5, 7, and 7 false positives. These improvements result in F1 gains of 3.44, 6.56, and 4.88 percentage points, with both precision and recall increasing in each combination. These results suggest that generalization makes the mined commonsense more applicable beyond the specific contexts of individual bug reports: it helps detectors identify additional true violations while avoiding spurious matches to context-specific rules. The consistent gains across all three approaches further show that generalization is not merely a mechanism for reducing rule redundancy, but an important step for improving the downstream effectiveness of the mined commonsense.
A Fosdem example~\cite{fosdem47} illustrates why generalization matters. After
repeated searches, the {filter and export buttons} disappear as complained in bug report. An
instance-level rule about persistent navigation elements (``\textit{Persistent {navigation elements} should remain visible or be restored when returning to primary screens}'') provides only
indirect guidance, whereas generalizing related rules about navigation
bars, toolbars, and persistent controls yields a broader expectation ``\textit{Persistent primary {navigation or toolbar controls} should remain visible and should not disappear as an unintended side effect of unrelated operations.}'' This
generalized rule directly matches the observed failure and enables the
detector to identify the bug.

\begin{paperbox}{RQ4}
Commonsense generalization improves downstream bug detection by
increasing true positives and reducing false positives, demonstrating
that generalized rules provide more effective test-oracle knowledge
than directly using instance-level rules.
\end{paperbox}

\subsection{Threats to Validity}

\textbf{Construct Validity.}
Faithfulness to a bug report does not necessarily establish that an
extracted expectation constitutes testing commonsense. We therefore
evaluate fidelity and commonsense validity separately on sampled rules,
using predefined criteria, independent ratings by two human experts, and review of disagreements. Inter-rater agreement is calculated
before discussion. These measures improve assessment consistency but
cannot eliminate shared author bias or fully represent the expectations
of the intended user populations. Bug-detection metrics also depend on
benchmark annotations, which may not exhaustively describe all genuine
failures in an execution.

\textbf{Internal Validity.}
Results may depend on LLM behavior and choices in prompting, grouping,
and retrieval. We compare original and commonsense-enhanced
configurations using the same execution traces, detector workflows,
and MLLM backbones, with a fixed knowledge base for augmentation.
We set the temperature to 0 and repeat each detection configuration
three times, although these controls do not eliminate inference
variability or configuration sensitivity. The generalization ablation
also holds downstream settings fixed, but changes in knowledge-base
organization and retrieved content may contribute to the observed
gains alongside semantic abstraction. To prevent direct reuse of
evaluation-derived knowledge, we exclude all evaluation bugs from
the construction corpus before extraction and generalization.
Nevertheless, prior model exposure to public bug reports cannot
be ruled out.

\textbf{External Validity.}
Our study uses two sources of open-source Android bug reports and
evaluates three detection techniques with two MLLM backbones on
151 reproducible bugs from 14 apps. This diversity broadens the
evaluation, but issue filtering and reproducibility requirements
may underrepresent poorly documented, unresolved, or
environment-dependent failures. The findings may not generalize to
other platforms, closed-source apps, or different user populations.
Moreover, excluding individual evaluation bugs does not by itself
establish generalization to unseen applications. Evaluation on
replayed failure-triggering traces measures recognition of observed
failures, rather than end-to-end bug discovery or false-alarm rates
on normal executions. Reported construction costs likewise depend
on the evaluated corpus and deployment settings.

\section{Related Work}
\label{section:relatedwork}
\subsection{Commonsense in Software Engineering}

Commonsense knowledge captures facts, expectations, and practical judgments that people routinely rely on but rarely state explicitly. Early work explored how exposing such knowledge to software could help systems reason beyond explicitly provided information~\cite{minsky2000commonsense}, infer omitted user information~\cite{lieberman2004beating}, and reduce explicit input in mobile contexts~\cite{lieberman2004go}. In software engineering, Ramal et al.~\cite{ramal2002disturbing} identified commonsense as a form of general knowledge distinct from technical and application-domain knowledge during software maintenance, and Dias et al.~\cite{dias2003organizing} incorporated such knowledge into a software-maintenance ontology. These studies suggest that software engineering activities often depend on knowledge that humans naturally take for granted.

Commonsense has also been used to recover implicit information in requirements engineering. Emebo et al.~\cite{emebo2016common} combined commonsense knowledge, domain ontologies, and text mining to identify implicit requirements, with subsequent work extending this direction to heterogeneous SRS artifacts~\cite{onyeka2019identifying} and proposing COTIR~\cite{onyeka2020using} for automatically localizing implicit requirements. These approaches exploit commonsense to recover behaviors and constraints that stakeholders omit because they consider them self-evident.

More directly related to our work, commonsense has been explored as a source of test oracles. Zaeem et al.~\cite{zaeem2014automated} encoded application-independent expectations for common mobile interactions, such as device rotation, lifecycle events, and gestures, enabling testing without app-specific specifications. Related Android testing work has also exploited cross-application behavioral commonalities: AppFlow~\cite{appflow2018} uses common UI structures and behaviors to construct reusable tests across apps, although such behaviors are predefined rather than automatically mined from failures. Fan et al.~\cite{fan2025commonsense} manually analyzed 2,708 bug reports from 948 open-source mobile apps, identified 1,006 (35.8\%) commonsense-violating bugs, and derived 358 principles covering UI content, layout, and interaction. They also automated detection for the most frequently violated principle. However, existing approaches still acquire testing commonsense largely through manual formulation or manual abstraction from failures. Our work addresses this limitation by automatically extracting behavioral expectations from individual bug reports, generalizing semantically related expectations into reusable commonsense rules, and operationalizing them as test oracles.

\subsection{Commonsense Knowledge Acquisition}

The usefulness of commonsense raises the complementary question of how such knowledge can be acquired. Existing work mainly follows two routes. One approach reuses external commonsense resources, such as COTIR, which combines WebChild with domain-specific knowledge bases~\cite{onyeka2020using}. The other constructs software-specific commonsense manually. Zaeem et al.~\cite{zaeem2014automated} manually identified reusable interaction features and encoded corresponding expectations, while Fan et al.~\cite{fan2025commonsense} manually inspected bug reports and distilled violated commonsense principles. Both approaches are useful, but their coverage depends on either pre-existing resources or manually identified expectations, leaving large-scale acquisition of software-specific commonsense unresolved.

Beyond software engineering, commonsense acquisition has long been studied in artificial intelligence. Early efforts relied heavily on human contribution: Cyc manually encoded large-scale commonsense knowledge~\cite{cyc}, Open Mind Common Sense solicited natural-language assertions from Web users~\cite{singh2002openmind}, ConceptNet integrated crowdsourced and curated knowledge into a general-purpose commonsense graph~\cite{speer2017conceptnet}, and ATOMIC collected inferential commonsense about everyday events~\cite{sap2019atomic}. Later work reduced human effort by mining large text collections. WebChild extracts fine-grained commonsense relations from Web content~\cite{tandon2014webchild}, while ASER derives large-scale knowledge about activities, states, events, and their relations from unstructured text~\cite{zhang2020aser}. Quasimodo~\cite{quasimodo2019} further mines commonsense from sources such as search queries and question-answering forums. Together, these studies suggest that source choice is critical for surfacing commonsense implicit in ordinary discourse. Such corpus-based acquisition, however, suffers from reporting bias because obvious facts and expectations are rarely stated explicitly~\cite{gordon2013reporting}. Gordon and Van Durme further observed that implicit commonsense can emerge from \emph{disconfirmed expectations}, where unusual outcomes reveal what is normally expected~\cite{gordon2013reporting}. Bug reports exhibit a similar structure because they document behaviors precisely when observed outcomes violate user expectations.

Pretrained language models provide another route to scalable acquisition. Davison et al.~\cite{davison2019commonsense} showed that relational commonsense can be mined from pretrained language models, while COMET~\cite{bosselut2019comet} generates new assertions for resources such as ConceptNet and ATOMIC. 
However, testing commonsense is not simply a collection of isolated behavioral facts, as what counts as commonsense depends on who shares the expectation and the context in which it applies. Prior studies characterize commonsense as being shared within a population~\cite{whiting2024framework}, while also showing that such expectations are contextual and defeasible, subject to enabling and blocking conditions~\cite{qasemi2022paco}. Together, these characteristics make scope an integral part of testing commonsense: a reusable rule should capture not only the expected behavior, but also the relevant user population, software situation, and conditions under which the expectation applies. 
Our work uses historical software failures as the acquisition source, automatically recovering structured behavioral expectations from individual bug reports and consolidating related expectations into reusable testing commonsense that can serve as test oracles.

\section{Conclusion and Future Work}
\label{section:conclusion}
This work presents \toolname, an automated approach for acquiring
reusable testing commonsense from mobile app bug reports. \toolname
extracts report-grounded instance-level commonsense rules and further
generalizes semantically related rules into reusable behavioral
knowledge that can augment existing LLM-based GUI bug-detection
techniques. Applying \toolname to 4,634 real-world bug reports yields
 1,399 generalized commonsense rules.
Human evaluation confirms the high quality of the constructed knowledge,
while comparison with prior manual analysis shows that our approach can
produce preferred rules and recover meaningful commonsense overlooked
by human experts. Incorporating the mined knowledge into existing
testing techniques consistently improves functional bug detection,
increasing true positives while reducing false positives.

These results demonstrate the feasibility and practical value of
automatically constructing testing commonsense at scale, reducing the
dependence of commonsense-based testing on manually formulated
behavioral expectations. Future work will extend the knowledge base to
broader software ecosystems, continuously incorporate newly observed
failures, and evaluate the mined commonsense in more complete
end-to-end testing scenarios.

\section{Data Availability}
The replication package, including tools and data, is publicly available~\cite{autotestsense}.

\bibliographystyle{ACM-Reference-Format}
\bibliography{references}

\end{document}